\documentclass[12pt,letterpaper]{article}
\usepackage[margin=1in]{geometry}
\usepackage{amsmath,amssymb,amsthm,booktabs}
\usepackage{titlesec}
\titleformat{\section}{\centering\bfseries\fontsize{14}{17}\selectfont}{\thesection.}{0.5em}{}
\newtheorem{proposition}{Proposition}
\newtheorem{corollary}{Corollary}
\newcommand{\Prb}{\mathop{\rm Pr}}
\begin{document}
\begin{titlepage}
\thispagestyle{empty}
\noindent\textsc{Working paper}\hfill December 2026\par
\vspace{5pt}
\hrule height 0.6pt
\vspace{72pt}
\begin{center}
{\fontsize{22}{27}\selectfont\bfseries Can extra cash cause\\more loans to default?\par}
\vspace{19pt}
{\large Petr Koklev\par}
\vspace{4pt}
Department of Product Analytics, Ozon Fintech
\end{center}
\vspace{46pt}
\noindent\textbf{Abstract}\par\smallskip
\noindent
A cash transfer can make it worthwhile to skip an affordable payment
today to protect a more valuable loan due after an uncertain paycheck.
We hold debts and the income law fixed. When households face the same
income lottery without advance signals, both the probability of at least
one default and the probability of two defaults can rise. The later
loan then becomes safer and each household's expected payoff increases.
Under log-concave income survival, we characterize the distributions
of repayment priorities that permit this outcome for some contracts.
Exponential income suffices whenever it is possible. Allowing households
to decide on both loans after income arrives rules out either increase.
\par\vspace{18pt}
\end{titlepage}

\section{Introduction}

A household can afford a small payment today. A second loan, more
valuable to the household, comes due after an uncertain paycheck.
With little cash, the household may pay the first loan because the
second seems beyond reach. A cash transfer can make it worthwhile to
skip the first payment and reserve the money for the second. If the
paycheck is small, the household then defaults on both. If it is large,
the household defaults on the first loan even though it could have
paid both without the transfer.

Can a transfer to the same households raise both the probability of at
least one default and the probability of two defaults? We hold the two
debts and the distribution of future income fixed. A change in payment choices could simply move
defaults between lenders. A strict increase at both
thresholds raises the expected value of every strictly increasing function
of the default count. We show that this can happen even as the later loan
becomes safer and each household's expected payoff increases.

Conway, Fischl-Lanzoni and Plosser (2025) ask which debts households
protect when they fall behind. Agorastos and Lepper (2024) study how
the timing of default affects repayment priorities. Ionescu and Ionescu
(2012, Theorems~3--5) characterize separate and joint default regions for student loans
and credit cards. De Giorgi, Drenik and Seira (2023) examine how a new
credit line affects earlier loans. In the model of Martins, Ricca and
Taburet (2025, Section~5), lenders compete for priority and borrowers
choose which debts to repay at a common date. Here the first deadline
passes before income is known, and we count defaults across all households.

Reserving cash for a later payment is a sequential allocation problem
with indivisible demands (Kleywegt and Papastavrou, 2001). A seller
with more capacity may reject an early booking to accommodate a larger
group later (Talluri and van Ryzin, 2004, p.~57). Our household
maximizes the value of the payments it makes. We give each default equal weight.

We first give an exact test for a given pair of loans. We then characterize
which distributions of repayment priorities allow both probabilities to
rise for some contracts and some income law with log-concave survival.
Exponential income suffices whenever this is possible. Finally, we show
how a second chance to pay changes the risks faced by each lender.

\section{Two payment deadlines}

The two loans, A and B, require payments $0<a<b$ at successive dates.
A default means the first crossing of a specified delinquency threshold
by the second date. Each deadline is the last chance to avoid that
crossing, including any ordinary grace period. A late installment need
not trigger the event. A subsequent cure cannot erase a past crossing.

The household has disposable cash $r\geq a$ at the first date. It can
carry cash forward at par but cannot borrow. Between the two dates it
receives nonnegative income $Y$ with finite mean and survival function
$S(z)=\Prb(Y\geq z)$. At the first deadline every household faces
the same conditional income law $S$ and has no further signal about $Y$.
It observes $Y$ before deciding on B. Missing one payment does not
accelerate the other. Payments restore no borrowing capacity and partial
payments confer no separate benefit.

\newpage
Let $I_A,I_B\in\{0,1\}$ indicate which crossings the household prevents.
With linear utility of terminal cash and gross benefits $a+v$ and $b+1$
from preventing the two crossings, the payoff is
\[
  r+Y-aI_A-bI_B+(a+v)I_A+(b+1)I_B=r+Y+vI_A+I_B.
\]
Gross benefits include the debt reduction and any continuation gains from
avoiding delinquency. We assume these benefits are additive across loans.
We take the common net gain on B as the unit of value. The
net gain $v>0$ on A is known to the household at the first date and has
continuous distribution function $H$ across households, independently
of $Y$. We hold both gains, the contracts and the income law fixed as cash changes. The cost of A still matters
because B is feasible only if $r-aI_A+Y\geq b$.

The household pays B whenever feasible. Its chances of doing so after
skipping and after paying A are $t$ and $s$, respectively, where
\[
 t=S(b-r),\qquad s=S(a+b-r),\qquad L=t-s=\Prb(b\leq r+Y<a+b).
\]
Thus $L$ is the probability that paying A costs the household the chance
to save B. The expected net repayment benefits of paying and skipping A
are $v+s$ and $t$. It skips A exactly when $v<L$, breaking ties in favor of payment. Ties have zero mass,
so the share skipping A is $h=H(L)$. For every $v$, the optimal expected
payoff $r+\mathbb E[Y]+\max\{v+s,t\}$ rises by at least the transfer,
since $s$ and $t$ cannot fall.

Let $N=2-I_A-I_B$ count defaults. Conditioning on the first choice gives
\begin{align}
 \Prb(N=0)&=s(1-h), & \Prb(N=2)&=(1-t)h, \label{eq:tails}\\
 \Prb(I_A=0)&=h, & \Prb(I_B=0)&=1-s-hL. \label{eq:loans}
\end{align}
For $r_1>r_0\geq a$, subscripts index the two cash levels.
Call an increase in both $\Prb(N\geq1)$ and $\Prb(N=2)$ a
\emph{strict reversal}. If $s_0=0$, the initial probability of at least one default is
already one. If $t_1=1$, the final probability of two defaults is zero.
In the remaining case $s_0>0$ and $t_1<1$, subtraction in
(\ref{eq:tails}) gives the following exact test for a strict reversal:
\begin{equation}
 h_1-h_0>\max\left\{(1-h_0)\frac{s_1-s_0}{s_1},
                   h_0\frac{t_1-t_0}{1-t_1}\right\}.
 \label{eq:test}
\end{equation}
Hence both $h$ and $L$ must rise, and (\ref{eq:loans}) implies a
strict fall in default risk on B.

To see the two effects, hold the income draw fixed. When $L_1>L_0$,
households with $L_0<v<L_1$ switch from paying A to skipping it.
If $Y\geq a+b-r_0$, they go from no defaults to one. If $Y<b-r_1$,
they go from one default to two. At intermediate incomes they miss
one payment either way. Write $\Delta$ for the change from $r_0$ to $r_1$.
Then
\[
  \Delta\Prb(N\geq1)=s_0\Delta h-(1-h_1)\Delta s,\qquad
  \Delta\Prb(N=2)=(1-t_1)\Delta h-h_0\Delta t.
\]
For a strict reversal, the increase due to switchers must exceed the
reduction among households that keep their strategy in each comparison.
A household can therefore prefer the transfer before income is known
and still regret skipping A once it sees its paycheck.

\newpage
\section{Which borrower priorities permit a reversal?}

Under log-concave survival, $S(z+a)/S(z)$ is nonincreasing in $z$
where defined. Indeed, concavity of $\log S$ makes its increments over
intervals of length $a$ nonincreasing wherever the logs are finite.
Once the numerator reaches zero it remains zero. Thus $s/t$, the chance
of being able to pay both loans conditional on having enough for B,
cannot fall as cash increases.

\begin{proposition}\label{pr:main}
Fix a continuous distribution function $H$ of positive relative benefits.
Some $0<a<b$, $a\leq r_0<r_1$ and nonnegative income with log-concave
survival yield a strict reversal if and only if there are $0<x<y<1$ with
\begin{equation}
 y[1-H(y)]<x[1-H(x)], \qquad
 (1-y)H(y)>(1-x)H(x).
 \label{eq:shape}
\end{equation}
Whenever such a reversal is possible, it is possible with exponential income.
\end{proposition}

\begin{proof}
Suppose both probabilities rise. We have $s_0>0$, $t_1<1$ and
$L_1>L_0$. Write $g_i=s_i/t_i$. Then $0<g_0\leq g_1<1$, where
$g_1<1$ follows from $L_1>0$. Hence $0<L_0<L_1<1$.

Define $F(x)=x[1-H(x)]$ and $G(x)=(1-x)H(x)$. At either cash level,
(\ref{eq:tails}) can be written as
\[
 \Prb(N=0)=\frac{g}{1-g}F(L),\qquad
 \Prb(N=2)=\left(1-\frac{s}{1-L}\right)G(L).
\]
The first multiplier is positive and cannot fall. Since fewer households
avoid all defaults, $F(L_1)<F(L_0)$. The second multiplier is positive
because $t<1$. It falls as $L$ rises and $s$ weakly increases.
Thus $G(L_1)>G(L_0)$. The actual cutoffs $x=L_0$ and $y=L_1$ satisfy
(\ref{eq:shape}).

Conversely, suppose (\ref{eq:shape}) holds. By strictness of the second
inequality, we can choose $y<c<1$ close enough to one that
$(c-y)H(y)>(c-x)H(x)$. Take unit-rate exponential income, set
$a=-\log(1-c)$ and choose $b>a-\log(x/c)$. With
$r_0=b+\log(x/c)$ and $r_1=b+\log(y/c)$ we have
$a<r_0<r_1<b$. Since $s_i/t_i=e^{-a}=1-c$, we get $L_0=x$ and $L_1=y$.
The probabilities of zero and two defaults are now $(1-c)F(L)/c$
and $(c-L)H(L)/c$.
The first falls and the second rises, as required.
\end{proof}

Proposition~\ref{pr:main} permits a choice of contracts and income law.
For given terms and income law the relevant test is (\ref{eq:test}).

\begin{corollary}\label{co:sharp}
If $H$ is 1-Lipschitz on $[0,1]$ and $s_1t_0\geq s_0t_1$,
a strict reversal is impossible. No larger uniform Lipschitz bound
suffices, even under exponential income.
\end{corollary}

\begin{proof}
Suppose a strict reversal occurs. Then $t_0\geq s_0>0$.
The ratio condition gives $\Delta s/s_1\geq\Delta t/t_1$.
By (\ref{eq:test}), $t_1\Delta h>(1-h_0)\Delta t$ and
$(1-t_1)\Delta h>h_0\Delta t$. Adding yields $\Delta h>\Delta t$.
The Lipschitz bound gives $\Delta h\leq\Delta L\leq\Delta t$, a contradiction.

For any $M>1$, take $v$ uniform on $[0,1/M]$ and choose exponential
income and $a$ so that $g=s/t\in(0,1-1/M)$ for $r<b$.
Put $K=M(1-g)>1$. On the nonempty interval $1/(2K)<t<\min\{1/2,1/K\}$
we have $h=Kt$. As $t$ increases, the probability $gt(1-Kt)$ of no
default falls and the probability $Kt(1-t)$ of two defaults rises. Choosing $b$ large enough makes the interval attainable
with $r\geq a$.
\end{proof}

\newpage
For example, take unit-rate exponential income, $v$ uniform on
$(0,1/2)$, $a=r_0=\log 4$, $b=\log 10$ and $r_1=\log 5$.
Then $t$ rises from $0.4$ to $0.5$, $s=t/4$ and $h=1.5t$.
The probability of any default rises from $96\%$ to $96.875\%$ and
that of two defaults from $36\%$ to $37.5\%$.

If $H(1)=1$, the Lipschitz bound forces $H(x)=x$ on $[0,1]$ by
comparison with each endpoint. Under the ratio condition a reversal
requires a secant slope greater than one on some interval. The
location of that interval matters. For example, take
$H(x)=x^\gamma$ on $[0,1]$ with $\gamma>0$. A reversal in
Proposition~\ref{pr:main} is possible exactly when $\gamma>1$.
Indeed, on $(0,1)$ the derivative of $\log(F/G)$ has the sign of
$1-x^\gamma-\gamma(1-x)$. Comparing $x^\gamma$ with its tangent at one,
this expression is nonnegative for $\gamma\leq1$, ruling out
(\ref{eq:shape}). For $\gamma>1$ it is strictly negative. At the maximum
of $G$, $x=\gamma/(1+\gamma)$, we therefore have $F'<0$.
Immediately to the left, $F$ falls and $G$ rises.

\section{Income information and a second chance}

The income restriction matters even with uniform priorities on $(0,1)$.
Consider a hypothetical lottery outside the log-concave class. Take
$a=60$ and $b=200$. With probability $0.6$, income is uniform on
$[0,80]$, and otherwise it is uniform on $[0,240]$. The pair consisting
of the range and the income draw is independent of $v$. Each household
faces this lottery and observes neither component before deciding whether to pay A.

With cash of 140, paying 60 leaves 80, so the household needs another
120 to protect B. Skipping A reduces that requirement to 60. The chance
of saving B rises from $s_0=0.20$ to $t_0=0.45$, so a quarter skip A.
With cash of 154, $s_1=67/300$ and $t_1=347/600$. The share skipping A
rises to $0.355$. The ratio $s/t$ falls from $4/9$ to $134/347$, so
Corollary~\ref{co:sharp} does not apply. Both default probabilities in the
last two rows of Table~\ref{tab:example} rise, while the risk on B falls
by more than eight percentage points.

\begin{table}[htbp]
\centering
\caption{Model probabilities at the two cash levels (percent)}
\label{tab:example}
\begin{tabular}{lrr}
\toprule
Event & Cash 140 & Cash 154\\
\midrule
A defaults & 25.000 & 35.500\\
B defaults & 73.750 & 65.064\\
At least one defaults & 85.000 & 85.595\\
Both default & 13.750 & 14.969\\
\bottomrule
\end{tabular}
\end{table}

The information assumption matters. If households learn only the range
before choosing, apply (\ref{eq:tails}) separately within each
range and average the resulting probabilities. For the same cash increase,
the chance of any default then falls by 1.75 percentage points, while
the chance of two rises by 2.83 points. Uniform priorities imply that
the share skipping A still equals the average of the two conditional
cutoffs. At 154 the cutoffs are $17/40$ and $1/4$, respectively.
Consequently, the lower range accounts for $60\%$ of households but
$51/71$ of those who skip A. Learning the range changes which households
skip A even though their total share stays the same.

\newpage
\noindent\textit{A second chance to pay.} Return to the lottery with the
range unknown. If the household waits, the lender grants an extension
with known probability $q\in[0,1]$. The draw is independent of the pair
$(v,Y)$ and occurs after the decision to wait but before A would cross
its threshold. An extension moves the deadline to the second date without
penalty. Without it, A crosses immediately.

Retain uniform priorities and assume $0<L<1$. A household granted an
extension saves B first whenever feasible because $v<1$. It also saves
A unless $b\leq r+Y<a+b$. Waiting therefore yields expected repayment
benefits $t+q(1-L)v$. Subtracting $v+s$ gives $L-dv$, where
$d=1-q+qL$. The share waiting is $h_q=L/d$.

At a fixed cash level, a higher $q$ lowers the probability $d$ that
a household which waits will default on A. The share waiting rises
just enough to offset this gain. A's default probability is $dh_q=L$,
whereas B's repayment probability $s+Lh_q$ rises. The two tails are
\[
  \Prb(N\geq1)=1-s+s(1-q)h_q,\qquad
  \Prb(N=2)=(1-t)(1-q)h_q.
\]
At $q=0.2$ the cash increase in Table~\ref{tab:example} raises these
probabilities by 0.24 and 0.81 percentage points. At $q=0.4$ only the
second rises.

The invariance of A's risk depends on the distribution of priorities.
For continuous $H$ and $q<1$, A's default probability is $dH(L/d)$.
Types with $v\geq1$ prefer paying A immediately, since for them the
gain from waiting is $(1-q)(L-v)<0$.
At $q=1$ the household can decide after observing income.
Even a household indifferent about waiting saves both loans whenever
possible and one otherwise, since A is always affordable.
For any positive priorities the two tail probabilities are then $1-s$
and zero. Neither can rise with cash.

\section{Implications}

Our mechanism requires two distinct last chances to prevent a default.
For U.S. closed-end consumer credit secured by the borrower's principal
dwelling, a servicer
that holds partial payments in a suspense account must treat them as a
periodic payment once enough has accumulated (Consumer Financial
Protection Bureau, Regulation Z, Section 1026.36(c)(1)(ii)).
This illustrates an amount threshold. An application must also establish
when each payment is credited and which delinquency event it prevents.

The result also depends on the loss of liquidity from paying A. If that
payment restores credit of at least $a$ before B is due, the household
can still make every B payment that was feasible before paying A.
Suppose each unit drawn adds one unit of cash and one unit of liability,
with no financing charge or change in net benefits. Paying A then strictly
dominates skipping it.

Suppose the two loans have fixed, additive losses $0<\ell_A<\ell_B$
upon default. A loss of at least $\ell_B$ occurs exactly when B defaults.
In the baseline its probability falls in every strict reversal.
By (\ref{eq:loans}), the change in expected loss is
$\ell_A\Delta h-\ell_B\Delta(s+hL)$. The extra defaults on A must
therefore be weighed against fewer defaults on B. The household, meanwhile,
gains in expectation even if a low paycheck leaves it in default on both
loans. A higher default count alone establishes neither higher expected
losses nor a decline in household welfare.

\clearpage
\section*{References}
\begingroup
\setlength{\parindent}{0pt}
\setlength{\parskip}{6pt}
Agorastos, D. and M. Lepper (2024) ``Time and punishment: Timing of default
and cross-debt repayment decisions'' in D. Agorastos,
\textit{Essays on Housing and Consumer Finance}, Ph.D. dissertation,
University of Pittsburgh, Chapter 3.

Consumer Financial Protection Bureau. Regulation Z, 12 CFR
\S~1026.36(c)(1)(ii), ``Partial payments.''

Conway, J., N. Fischl-Lanzoni and M. Plosser (2025) ``When the household
pie shrinks, who gets their slice?'' \textit{Liberty Street Economics},
Federal Reserve Bank of New York, March 6.

De Giorgi, G., A. Drenik and E. Seira (2023) ``The extension of credit
with nonexclusive contracts and sequential banking externalities''
\textit{American Economic Journal: Economic Policy} \textbf{15}(1), 233--271.

Ionescu, F. and M. Ionescu (2012) ``The interplay between student loans
and credit cards: Implications for default'' \textit{Human Capital and
Economic Opportunity Working Group}, Working Paper 2012-014,
University of Chicago.

Kleywegt, A.J. and J.D. Papastavrou (2001) ``The dynamic and stochastic
knapsack problem with random sized items''
\textit{Operations Research} \textbf{49}(1), 26--41.

Martins, T.C., B. Ricca and A. Taburet (2025) ``Competing for loan informal
seniority: Theory and evidence'' \textit{Working Paper Series} 632,
Banco Central do Brasil.

Talluri, K.T. and G.J. van Ryzin (2004)
\textit{The Theory and Practice of Revenue Management}, Kluwer Academic
Publishers: Boston.
\endgroup
\end{document}